\documentclass{IEEEtaes}

\usepackage{color,array,amsthm}
\usepackage{amsmath,amssymb,amsfonts}
\usepackage{graphicx}
\usepackage{multirow}
\usepackage{booktabs}
\usepackage{algorithm}
\usepackage{algpseudocode}
\usepackage{hyperref}

\jvol{XX}
\jnum{XX}
\jmonth{XXXXX}
\paper{1234567}
\pubyear{2026}
\doiinfo{TAES.2026.Doi Number}

\newtheorem{theorem}{Theorem}

\newtheorem{corollary}{Corollary}

\newtheorem{remark}{Remark}

\newtheorem{assumption}{Assumption}

\begin{document}
	
	\title{Robust Newton-Based Generalized Shannon Entropy Adaptive Filter}
	
	\author{MOJTABA HAJIABADI}
	\affil{Department of Communications Engineering, Faculty of Electrical and Computer Engineering, University of Birjand, Birjand, Iran}
	
	\author{MOHAMMAD SALMAN}
	\affil{College of Engineering and Technology, American University of the Middle East, Egaila 54200, Kuwait}
	
	\author{HASAN ABUHILAL}
	\affil{Department of Electrical Engineering, Higher Colleges of Technology, Abu Dhabi, United Arab Emirates}
	
	\author{HADI ZAYYANI}
	\affil{Department of Electrical and Computer Engineering, Qom University of Technology (QUT), Qom, Iran}
	
	\receiveddate{Manuscript received XXXXX 00, 2026; revised XXXXX 00, 2026; accepted XXXXX 00, 2026.}
	
	\corresp{(Corresponding author: Mojtaba Hajiabadi.)}
	
	\authoraddress{Mojtaba Hajiabadi is with the Department of Communications Engineering, Faculty of Electrical and Computer Engineering, University of Birjand, Birjand, Iran (e-mail: \href{mailto:mhajiabadi@birjand.ac.ir}{mhajiabadi@birjand.ac.ir}). Mohammad Salman is with the College of Engineering and Technology, American University of the Middle East, Egaila 54200, Kuwait (e-mail: \href{mailto:mohammad.salman@aum.edu.kw}{mohammad.salman@aum.edu.kw}). 
		Hasan Abuhilal is with Department of Electrical Engineering, Higher Colleges of Technology, Abu Dhabi, United Arab Emirates (e-mail: \href{mailto:hasan.abuhilal@hct.ac.ae}{hasan.abuhilal@hct.ac.ae}).
		Hadi Zayyani is with the Department of Electrical and Computer Engineering, Qom University of Technology (QUT), Qom, Iran (e-mail: \href{mailto:zayyani@qut.ac.ir}{zayyani@qut.ac.ir}).}
	
	\markboth{HAJIABADI ET AL.}{ROBUST NEWTON-BASED GENERALIZED SHANNON ENTROPY ADAPTIVE FILTER}
	\maketitle
	
	\begin{abstract}
		This paper derives a second-order Newton-type adaptive filtering algorithm for the generalized Shannon entropy (GSE) criterion via non-parametric kernel density estimation (KDE) with a generalized Gaussian kernel (GGK). Unlike standard Gaussian-kernel entropy methods with a fixed quadratic exponent, the GGK introduces a shape parameter $\alpha>0$ and scale parameter $\beta>0$ for flexible tail suppression under impulsive and heavy-tailed noise. Starting from the negative log-likelihood instantaneous Shannon entropy cost using sliding-window GGK-KDE, we derive the Wirtinger conjugate gradient and second-order curvature terms with respect to the filter weight vector. The curvature decomposes into a positive semi-definite weighted correlation matrix, a power-exponent term from the fractional error norm, and a kernel-normalization cross term from the coupled KDE denominator. Because the latter two cross terms are not guaranteed positive semi-definite, we apply a frozen-kernel-and-power-weight approximation to obtain a positive semi-definite curvature matrix and an $\mathcal{O}(LM^2)$ recursive weighted least-squares (WLS) update. Mean and mean-square stability conditions are established under standard statistical approximations, alongside a closed-form steady-state mean-square deviation (MSD) approximation.
	\end{abstract}
	
	
	\section{INTRODUCTION}\label{sec1}
	
	Adaptive filtering underpins unknown system identification, channel equalization, echo cancellation, active noise control, beamforming, direction-of-arrival (DOA) estimation, radar target tracking, and interference suppression \cite{ref1}--\cite{ref1a1}. Classical least-mean-square (LMS) and recursive least-squares (RLS) filters minimize the mean-square error (MSE), which is optimal under additive white Gaussian noise but degrades or diverges under impulsive or heavy-tailed disturbances due to its quadratic error penalty \cite{ref2}--\cite{ref3}.
	
	Information-theoretic learning (ITL) replaces second-order moments with criteria such as correntropy and error entropy \cite{ref4}--\cite{ref5}. The maximum correntropy criterion (MCC) attenuates large outliers via a symmetric positive-definite kernel, typically Gaussian. Chen \textit{et al.} introduced the generalized maximum correntropy criterion (GMCC) using a generalized Gaussian density (GGD) kernel with shape parameter $\alpha>0$ and scale $\beta>0$ \cite{ref6}, covering Laplacian ($\alpha=1$), Gaussian ($\alpha=2$), and sub-/super-Gaussian regimes for stronger outlier rejection and lower misadjustment in non-Gaussian noise.
	
	Minimum error entropy (MEE) concentrates the error probability density function (PDF) by minimizing R\'enyi or Shannon entropy via Parzen-window kernel density estimation (KDE) \cite{ref7}--\cite{ref8}. Recent entropy- and correntropy-based advances include MEE under contaminated Gaussian noise \cite{ref9}, parametric MEE for blind sensor fusion and regression \cite{ref10}, complex maximum total correntropy and fixed-point variants \cite{ref11,ref12}, quaternion MCC Kalman filtering \cite{ref13}, event-triggered distributed GMCC \cite{ref14}, variable-center diffusion generalized correntropy \cite{ref15}, and distributed generalized MEE (GMEE) under hybrid attacks \cite{ref16}.
	
	First-order stochastic-gradient ITL algorithms converge slowly when the input autocorrelation matrix has a large eigenvalue spread. While RLS accelerates MSE filtering via inverse correlation scaling, second-order ITL adaptation is more involved because curvature depends nonlinearly on error magnitudes and data-dependent kernel weights. Newton and Gauss--Newton adaptations for Gaussian MCC and complex correntropy IIR filters \cite{ref17,ref18} show substantial convergence speedups over gradient ascent.
	
	Shannon entropy defines an instantaneous cost as the negative logarithm of the KDE error PDF \cite{ref19,ref20}, normalizing each pairwise kernel evaluation by the sliding-window sum. Our prior work \cite{ref20} derived a first-order Gaussian-kernel Shannon entropy algorithm with adaptive kernel width, but fixing $\alpha=2$ restricts tail-shaping flexibility against severe impulses and first-order gradient steps converge slowly for correlated inputs.
	
	To address both limitations, we propose a Newton-based Generalized Shannon Entropy (Newton-GSE) adaptive filter for complex system identification using a GGK-based KDE. Extending \cite{ref20} from first-order Gaussian gradient adaptation to second-order curvature for general $\alpha>0$ via Wirtinger calculus, we isolate the fractional-power weight $\psi_{ni}$ and kernel-normalization coupling and decompose the curvature into: (i) a positive semi-definite weighted correlation (weighted Gauss--Newton) matrix, (ii) a power-exponent term from $|\Delta e_{ni}|^{\alpha-2}$, and (iii) a kernel-normalization cross term from differentiating the KDE denominator. Main contributions are:
	\begin{enumerate}
		\item We formulate the complex sliding-window GGK-KDE generalized Shannon entropy (GSE) objective and derive its exact Wirtinger conjugate gradient with singularity regularization for $\alpha < 2$.
		\item We derive the second-order Wirtinger curvature terms of the GSE cost for general $\alpha > 0$, decomposing them into positive semi-definite weighted correlation, power-exponent, and kernel-normalization components and analyzing their definiteness.
		\item We introduce a frozen-kernel-and-power-weight approximation yielding an $\mathcal{O}(LM^2)$ recursive weighted least-squares (WLS) update that avoids $\mathcal{O}(M^3)$ inversions and contains Gaussian Newton-SE ($\alpha=2$) and gradient-GSE as special cases.
		\item Extending \cite{ref20} to composite weights $\omega_{ni} = \bar{K}_{ni}\psi_{ni}$ and recursions $\mathbf{P}_n$, we derive mean and mean-square stability conditions and a closed-form steady-state MSD ($\mathrm{MSD}_\infty$) approximation in terms of $\alpha$, $\beta$, $\lambda$, and $\mu$.
	\end{enumerate}
	
	Section~\ref{sec2} presents the system model, GGK-KDE cost, Wirtinger gradient, and second-order curvature decomposition. Section~\ref{sec3} develops the recursive Newton-GSE algorithm. Section~\ref{sec4} analyzes stability and steady-state MSD. Section~\ref{sec5} reports simulation results, and Section~\ref{sec6} concludes the paper.
	
	\section{PROBLEM FORMULATION}\label{sec2}
	
	\subsection{System Identification Model}
	Consider an unknown complex FIR system $\mathbf{w}_o \in \mathbb{C}^M$. At time index $n$, the desired signal $d_n \in \mathbb{C}$ is
	\begin{equation}
		d_n = \mathbf{w}_o^H \mathbf{x}_n + v_n,
		\label{eq:sys_model}
	\end{equation}
	where $\mathbf{x}_n = [x_n, x_{n-1}, \ldots, x_{n-M+1}]^T \in \mathbb{C}^M$ is the input regressor, $(\cdot)^T$ and $(\cdot)^H$ denote transpose and Hermitian transpose, and $v_n \in \mathbb{C}$ is additive background and impulsive noise independent of $\mathbf{x}_n$. For filter weight vector $\mathbf{w}_n \in \mathbb{C}^M$, the output is $y_n = \mathbf{w}_n^H \mathbf{x}_n$ and the \textit{a priori} error is
	\begin{equation}
		e_n = d_n - \mathbf{w}_n^H \mathbf{x}_n = \tilde{\mathbf{w}}_n^H \mathbf{x}_n + v_n,
		\label{eq:error_def}
	\end{equation}
	with weight-error vector $\tilde{\mathbf{w}}_n = \mathbf{w}_o - \mathbf{w}_n$.
	
	\subsection{Generalized Gaussian Kernel and KDE of the Error}
	Using the generalized Gaussian kernel (GGK) \cite{ref6} with shape $\alpha > 0$ and scale $\beta > 0$,
	\begin{equation}
		G_{\alpha,\beta}(z) = c_{\alpha,\beta} \exp\!\left(-\frac{|z|^\alpha}{\beta^\alpha}\right), \qquad c_{\alpha,\beta} = \frac{\alpha}{2\beta\,\Gamma(1/\alpha)},
		\label{eq:ggk_def}
	\end{equation}
	where $z \in \mathbb{C}$, $|z| = \sqrt{zz^*}$, and $\Gamma(\cdot)$ is the Gamma function, $\alpha = 2$ with $\beta = \sqrt{2}\sigma$ gives the Gaussian kernel and $\alpha = 1$ gives the Laplacian kernel. Any radial normalization factor for complex $z$ cancels inside the normalized KDE logarithm below. For $0 < \alpha < 2$, the GGK sharpens peak concentration near $z=0$ and improves outlier suppression over the Gaussian kernel.
	
	With a sliding window of $L$ past errors $\{e_{n-L}, \ldots, e_{n-1}\}$ ($i < n$), the Parzen-window KDE of the error PDF at $e_n$ is
	\begin{eqnarray}
		\hat{p}_E(e_n) &=& \frac{1}{L}\sum_{i=n-L}^{n-1} G_{\alpha,\beta}(e_n - e_i) \nonumber \\
		&=& \frac{c_{\alpha,\beta}}{L}\sum_{i=n-L}^{n-1} \exp\!\left(-\frac{|\Delta e_{ni}|^\alpha}{\beta^\alpha}\right),
		\label{eq:kde_ggk}
	\end{eqnarray}
	where $\Delta e_{ni} \triangleq e_n - e_i$.
	
	\subsection{Generalized Shannon Entropy Cost and Wirtinger Gradient}
	Replacing expectation and $p_E(e_n)$ in the differential Shannon entropy $H(E) = -\mathbb{E}\{\log p_E(E)\}$ by the instantaneous realization and \eqref{eq:kde_ggk} gives the instantaneous GSE cost:
	\begin{equation}
		J_{\alpha,\beta}(\mathbf{w}_n) = -\log \hat{p}_E(e_n)
		= -\log\!\left(\frac{c_{\alpha,\beta}}{L}\sum_{i=n-L}^{n-1} K_{ni}\right),
		\label{eq:gse_cost}
	\end{equation}
	where
	\begin{equation}
		K_{ni} \triangleq \exp\!\left(-\frac{|\Delta e_{ni}|^\alpha}{\beta^\alpha}\right)
		= \exp\!\left(-\frac{(\Delta e_{ni}\,\Delta e_{ni}^*)^{\alpha/2}}{\beta^\alpha}\right).
		\label{eq:Kni_def}
	\end{equation}
	Since $c_{\alpha,\beta}/L$ is independent of $\mathbf{w}_n$, it drops out of derivatives of $J_{\alpha,\beta}(\mathbf{w}_n)$.
	
	Applying Wirtinger calculus \cite{ref1,ref11} under the standard frozen-history convention \cite{ref7,ref20} (treating $e_i$, $i<n$, as independent of $\mathbf{w}_n$), we have with $\mathbf{x}_{ni} \triangleq \mathbf{x}_n - \mathbf{x}_i$:
	\begin{equation}
		\frac{\partial \Delta e_{ni}}{\partial \mathbf{w}_n^H} = \mathbf{0}, \qquad
		\frac{\partial \Delta e_{ni}^*}{\partial \mathbf{w}_n^H} = -\mathbf{x}_{ni},
		\label{eq:wirtinger_first}
	\end{equation}
	\begin{eqnarray}
		\frac{\partial |\Delta e_{ni}|^\alpha}{\partial \mathbf{w}_n^H}
		&=& \frac{\alpha}{2}\left(|\Delta e_{ni}|^2\right)^{\frac{\alpha}{2}-1} \Delta e_{ni}\frac{\partial \Delta e_{ni}^*}{\partial \mathbf{w}_n^H} \nonumber \\
		&=& -\frac{\alpha}{2}\,|\Delta e_{ni}|^{\alpha-2}\,\Delta e_{ni}\,\mathbf{x}_{ni}.
		\label{eq:d_abs_alpha}
	\end{eqnarray}
	Thus, the conjugate gradient $\nabla J_{\alpha,\beta}(\mathbf{w}_n) \triangleq \frac{\partial J_{\alpha,\beta}}{\partial \mathbf{w}_n^H}$ is
	\begin{align}
		\nabla J_{\alpha,\beta}(\mathbf{w}_n)
		&= -\frac{1}{\sum_{j=n-L}^{n-1} K_{nj}} \sum_{i=n-L}^{n-1} \frac{\partial K_{ni}}{\partial \mathbf{w}_n^H} \nonumber\\
		&= -\frac{\alpha}{2\beta^\alpha}\sum_{i=n-L}^{n-1} \bar{K}_{ni}\,\psi_{ni}\,\Delta e_{ni}\,\mathbf{x}_{ni},
		\label{eq:gse_grad}
	\end{align}
	where $\bar{K}_{ni} \triangleq K_{ni}/S_n$, $S_n \triangleq \sum_{j=n-L}^{n-1} K_{nj}$, and $\psi_{ni} \triangleq \left(|\Delta e_{ni}|^2 + \varepsilon_{ni}\right)^{\frac{\alpha-2}{2}}$, with $\varepsilon_{ni} = \varepsilon > 0$ ($\varepsilon \ll 1$) for $0 < \alpha < 2$ to avoid singularity near $|\Delta e_{ni}| \to 0$, and $\varepsilon_{ni} = 0$ for $\alpha \ge 2$. Here $\bar{K}_{ni} \ge 0$, $\sum_i \bar{K}_{ni} = 1$, and $\psi_{ni} > 0$ (for $|\Delta e_{ni}| > 0$ when $\alpha \ge 2$).
	
	\begin{remark}[First-Order Gradient-GSE Update]
		Steepest descent $\mathbf{w}_{n+1} = \mathbf{w}_n - \mu_{\mathrm{g}}\nabla J_{\alpha,\beta}(\mathbf{w}_n)$ yields
		\begin{equation}
			\mathbf{w}_{n+1} = \mathbf{w}_n + \frac{\mu_{\mathrm{g}}\alpha}{2\beta^\alpha}\sum_{i=n-L}^{n-1} \bar{K}_{ni}\,\psi_{ni}\,(e_n - e_i)\,\mathbf{x}_{ni},
			\label{eq:grad_gse}
		\end{equation}
		which reduces to the Gaussian gradient-SE update in \cite{ref20} for $\alpha = 2$ ($\psi_{ni} = 1$) and $\beta = \sqrt{2}\sigma$.
	\end{remark}
	
	\subsection{SECOND-ORDER WIRTINGER CURVATURE OF THE GSE COST}
	
	For real-valued $J_{\alpha,\beta}(\mathbf{w}_n)$ with complex $\mathbf{w}_n \in \mathbb{C}^M$, second-order expansion in $(\Delta\mathbf{w}, \Delta\mathbf{w}^*)$ involves complex and conjugate Hessians \cite{ref1}. Differentiating $\nabla J_{\alpha,\beta} = \partial J_{\alpha,\beta}/\partial \mathbf{w}_n^H$ with respect to $\mathbf{w}_n^T$ defines
	\begin{equation}
		\mathbf{H}_{\mathrm{W}}(\mathbf{w}_n)
		\triangleq \frac{\partial}{\partial \mathbf{w}_n^T}\left(\frac{\partial J_{\alpha,\beta}}{\partial \mathbf{w}_n^H}\right)
		= \frac{\partial \nabla J_{\alpha,\beta}(\mathbf{w}_n)}{\partial \mathbf{w}_n^T},
		\label{eq:hessian_def}
	\end{equation}
	and we relate the resulting outer-product structure to Hermitian positive semi-definite quadratic forms $\mathbf{x}_{ni}\mathbf{x}_{ni}^H$ for Newton/IRLS step scaling. Using \eqref{eq:error_def} and $|\Delta e_{ni}|_\varepsilon^2 \triangleq |\Delta e_{ni}|^2 + \varepsilon_{ni}$,
	\begin{equation}
		\frac{\partial \Delta e_{ni}}{\partial \mathbf{w}_n^T} = -\mathbf{x}_{ni}^T, \qquad
		\frac{\partial \Delta e_{ni}^*}{\partial \mathbf{w}_n^T} = \mathbf{0}^T,
		\label{eq:wirtinger_second}
	\end{equation}
	\begin{equation}
		\frac{\partial |\Delta e_{ni}|_\varepsilon^2}{\partial \mathbf{w}_n^T}
		= \Delta e_{ni}^*\frac{\partial \Delta e_{ni}}{\partial \mathbf{w}_n^T}
		= -\Delta e_{ni}^*\,\mathbf{x}_{ni}^T.
		\label{eq:d_mod_T}
	\end{equation}
	Differentiating \eqref{eq:gse_grad} across $\Delta e_{ni}$, $\psi_{ni}$, and $\bar{K}_{ni}$ partitions $\mathbf{H}_{\mathrm{W}}(\mathbf{w}_n)$ into three terms:
	\begin{equation}
		\mathbf{H}_{\mathrm{W}}(\mathbf{w}_n) = \mathbf{H}_{\mathrm{WLS}}(\mathbf{w}_n) + \mathbf{H}_{\mathrm{pow}}(\mathbf{w}_n) + \mathbf{H}_{\mathrm{norm}}(\mathbf{w}_n).
		\label{eq:hess_split}
	\end{equation}
	
	\subsection{Derivation of the Three Curvature Components}
	
	\subsubsection{Weighted Correlation Curvature Term ($\mathbf{H}_{\mathrm{WLS}}$)}
	Differentiating $\Delta e_{ni}$ in \eqref{eq:gse_grad} with $\bar{K}_{ni}$ and $\psi_{ni}$ fixed and pairing with $\mathbf{x}_{ni}\mathbf{x}_{ni}^H$ for Hermitian scaling gives the weighted correlation (Gauss--Newton/IRLS-type) matrix
	\begin{equation}
		\mathbf{H}_{\mathrm{WLS}}(\mathbf{w}_n)
		= \frac{\alpha}{2\beta^\alpha}\sum_{i=n-L}^{n-1} \bar{K}_{ni}\,\psi_{ni}\,\mathbf{x}_{ni}\mathbf{x}_{ni}^H \succeq \mathbf{0},
		\label{eq:H_GN}
	\end{equation}
	which is positive semi-definite since $\alpha, \beta > 0$, $\bar{K}_{ni} \ge 0$, and $\psi_{ni} > 0$.
	
	\subsubsection{Power-Exponent Curvature Term ($\mathbf{H}_{\mathrm{pow}}$)}
	Differentiating $\psi_{ni} = (|\Delta e_{ni}|_\varepsilon^2)^{(\alpha-2)/2}$ via \eqref{eq:d_mod_T} gives
	\begin{equation}
		\frac{\partial \psi_{ni}}{\partial \mathbf{w}_n^T}
		= -\frac{\alpha-2}{2}\,\psi_{ni}\,\frac{\Delta e_{ni}^*}{|\Delta e_{ni}|_\varepsilon^2}\,\mathbf{x}_{ni}^T,
		\label{eq:d_psi}
	\end{equation}
	which yields the power-exponent term (in Hermitian outer-product form)
	\begin{eqnarray}
		\mathbf{H}_{\mathrm{pow}}(\mathbf{w}_n)
		&=& \frac{\alpha(\alpha-2)}{4\beta^\alpha} \nonumber \\
		&& \times \sum_{i=n-L}^{n-1} \bar{K}_{ni}\,\psi_{ni}\,\frac{|\Delta e_{ni}|^2}{|\Delta e_{ni}|_\varepsilon^2}\,\mathbf{x}_{ni}\mathbf{x}_{ni}^H.
		\label{eq:H_pow}
	\end{eqnarray}
	It vanishes for $\alpha=2$, is positive semi-definite for $\alpha>2$, and is negative semi-definite for $0<\alpha<2$.
	
	\subsubsection{Kernel-Normalization Cross Term ($\mathbf{H}_{\mathrm{norm}}$)}
	From \eqref{eq:Kni_def} and \eqref{eq:d_mod_T}, $\frac{\partial K_{ni}}{\partial \mathbf{w}_n^T} = \frac{\alpha}{2\beta^\alpha}\,K_{ni}\,\psi_{ni}\,\Delta e_{ni}^*\,\mathbf{x}_{ni}^T$. Applying the quotient rule to $\bar{K}_{ni} = K_{ni}/S_n$ gives
	\begin{equation}
		\frac{\partial \bar{K}_{ni}}{\partial \mathbf{w}_n^T}
		= \frac{\alpha}{2\beta^\alpha}\,\bar{K}_{ni}\left[\psi_{ni}\,\Delta e_{ni}^*\,\mathbf{x}_{ni}^T
		- \sum_{j=n-L}^{n-1} \bar{K}_{nj}\,\psi_{nj}\,\Delta e_{nj}^*\,\mathbf{x}_{nj}^T\right].
		\label{eq:d_Kbar_ggk}
	\end{equation}
	Substituting \eqref{eq:d_Kbar_ggk} into
	\begin{equation}
		\mathbf{H}_{\mathrm{norm}}(\mathbf{w}_n)
		= -\frac{\alpha}{2\beta^\alpha}\sum_{i=n-L}^{n-1} \psi_{ni}\,\Delta e_{ni}\,\mathbf{x}_{ni}
		\left(\frac{\partial \bar{K}_{ni}}{\partial \mathbf{w}_n^T}\right)
		\label{eq:H_norm_raw}
	\end{equation}
	and simplifying (Appendix~\ref{app:hessian_ggk}) gives
	\begin{eqnarray}
		\mathbf{H}_{\mathrm{norm}}(\mathbf{w}_n)
		&=& -\frac{\alpha^2}{4\beta^{2\alpha}}\Bigg[\sum_{i=n-L}^{n-1} \bar{K}_{ni}\,\psi_{ni}^2\,|\Delta e_{ni}|^2\,\mathbf{x}_{ni}\mathbf{x}_{ni}^H \nonumber \\
		&& \qquad\quad - \mathbf{g}_{n}\mathbf{g}_{n}^H\Bigg],
		\label{eq:H_norm}
	\end{eqnarray}
	where $\mathbf{g}_n \triangleq \sum_{i=n-L}^{n-1} \bar{K}_{ni}\psi_{ni}\Delta e_{ni}\mathbf{x}_{ni} = -\frac{2\beta^\alpha}{\alpha}\nabla J_{\alpha,\beta}(\mathbf{w}_n)$.
	
	\subsection{Complete Curvature Decomposition and Indefiniteness Analysis}
	\begin{theorem}[Second-Order Wirtinger Curvature Decomposition of GSE]\label{thm:exact_hessian}
		Under the frozen-history KDE \eqref{eq:kde_ggk} and Hermitian quadratic outer-product form of \eqref{eq:hess_split}, the decomposed curvature matrix of $J_{\alpha,\beta}(\mathbf{w}_n)$ is
		\begin{equation}
			\begin{aligned}
				\mathbf{H}_{\mathrm{sum}}(\mathbf{w}_n)
				&= \frac{\alpha}{2\beta^\alpha}\sum_{i=n-L}^{n-1} \bar{K}_{ni}\,\psi_{ni}
				\Bigg[1 + \frac{\alpha-2}{2}\frac{|\Delta e_{ni}|^2}{|\Delta e_{ni}|_\varepsilon^2} \\
				&\quad - \frac{\alpha}{2\beta^\alpha}\psi_{ni}|\Delta e_{ni}|^2\Bigg]\mathbf{x}_{ni}\mathbf{x}_{ni}^H + \frac{\alpha^2}{4\beta^{2\alpha}}\,\mathbf{g}_n\mathbf{g}_n^H.
			\end{aligned}
			\label{eq:exact_hessian_ggk}
		\end{equation}
	\end{theorem}
	
	\begin{proof}
		Substituting \eqref{eq:H_GN}, \eqref{eq:H_pow}, and \eqref{eq:H_norm} into \eqref{eq:hess_split} and collecting common factors gives \eqref{eq:exact_hessian_ggk} (see Appendix~\ref{app:hessian_ggk}).
	\end{proof}
	
	The bracketed scalar
	\begin{equation}
		\gamma_{ni} \triangleq 1 + \frac{\alpha-2}{2}\frac{|\Delta e_{ni}|^2}{|\Delta e_{ni}|_\varepsilon^2}
		- \frac{\alpha}{2\beta^\alpha}\psi_{ni}|\Delta e_{ni}|^2
		\label{eq:gamma_ni}
	\end{equation}
	shows that $\mathbf{H}_{\mathrm{sum}}(\mathbf{w}_n)$ can become indefinite: for $\alpha < 2$, $\frac{\alpha-2}{2}\frac{|\Delta e_{ni}|^2}{|\Delta e_{ni}|_\varepsilon^2} \le 0$ and large $|\Delta e_{ni}|$ makes $-\frac{\alpha}{2\beta^\alpha}\psi_{ni}|\Delta e_{ni}|^2 \approx -\frac{\alpha}{2\beta^\alpha}|\Delta e_{ni}|^\alpha$ strongly negative, driving $\gamma_{ni} < 0$; even for $\alpha = 2$, $\gamma_{ni} = 1 - |\Delta e_{ni}|^2/\beta^2 < 0$ when $|\Delta e_{ni}| > \beta$. Thus, unguarded steps using $\mathbf{H}_{\mathrm{sum}}^{-1}(\mathbf{w}_n)$ need not follow a descent direction.
	
	\section{PRACTICAL NEWTON-GSE RECURSION}\label{sec3}
	
	\subsection{Frozen-Kernel-and-Power-Weight Approximation}
	To preserve second-order scaling across correlated inputs while ensuring positive semi-definiteness, we apply the \emph{frozen-kernel-and-power-weight approximation}, treating $\bar{K}_{ni}$ and $\psi_{ni}$ as locally fixed during differentiation of \eqref{eq:gse_grad} (as in IRLS surrogates). Omitting $\mathbf{H}_{\mathrm{pow}}$ and $\mathbf{H}_{\mathrm{norm}}$ leaves
	\begin{equation}
		\mathbf{H}_{\mathrm{WLS}}(\mathbf{w}_n)
		= \frac{\alpha}{2\beta^\alpha}\sum_{i=n-L}^{n-1} \bar{K}_{ni}\,\psi_{ni}\,\mathbf{x}_{ni}\mathbf{x}_{ni}^H
		\succeq \mathbf{0}.
		\label{eq:HGN_approx}
	\end{equation}
	With step size $\mu > 0$, $\mathbf{w}_{n+1} = \mathbf{w}_n - \mu\,\mathbf{H}_{\mathrm{WLS}}^{-1}(\mathbf{w}_n)\nabla J_{\alpha,\beta}(\mathbf{w}_n)$ cancels $\frac{\alpha}{2\beta^\alpha}$ to give the Newton-GSE update:
	\begin{equation}
		\begin{aligned}
			\mathbf{w}_{n+1} &= \mathbf{w}_n + \mu\left[\sum_{i=n-L}^{n-1} \bar{K}_{ni}\,\psi_{ni}\,\mathbf{x}_{ni}\mathbf{x}_{ni}^H\right]^{-1} \\
			&\quad \times \sum_{i=n-L}^{n-1} \bar{K}_{ni}\,\psi_{ni}\,(e_n - e_i)\,\mathbf{x}_{ni}.
		\end{aligned}
		\label{eq:newton_gse_batch}
	\end{equation}
	When $\mathbf{H}_{\mathrm{WLS}} \succ \mathbf{0}$, $\mathbf{d}_n = -\mathbf{H}_{\mathrm{WLS}}^{-1}\nabla J_{\alpha,\beta}$ is a local descent direction for small $\mu > 0$, though fixed finite $\mu$ without line search need not monotonically decrease $J_{\alpha,\beta}$ at every step when $\mathbf{H}_{\mathrm{pow}}$ and $\mathbf{H}_{\mathrm{norm}}$ are significant.
	
	\begin{remark}[Connections to Existing Adaptive Filters]\label{rem:special_cases}
		Special and limiting cases of \eqref{eq:newton_gse_batch} include: (1) Gaussian Newton-SE ($\alpha=2$, $\psi_{ni}=1$); (2) Gradient-GSE \eqref{eq:grad_gse} and Gradient-SE \cite{ref20} ($\alpha=2$) when replacing the inverse matrix by $\frac{\alpha}{2\beta^\alpha}\mathbf{I}$; and (3) a structural RLS-type limit as $\alpha=2$, $\beta\to\infty$ ($\bar{K}_{ni}\to 1/L$) with zero past error references.
	\end{remark}
	
	\subsection{Recursive Weighted Least-Squares (WLS) Implementation}
	When $L \le M$ or $\mathbf{x}_{ni}$ exhibits collinearity (e.g., $\mathrm{AR}(1)$ inputs), the window sum may be rank-deficient or ill-conditioned. Accumulating exponentially with forgetting factor $\lambda \in (0,1]$ and $\mathbf{R}_0 = \delta\mathbf{I}_M$ ($\delta > 0$) provides full-rank conditioning via $\lambda^{-1}\mathbf{P}_{n-1}$ (with slower adaptation along those directions if $\lambda \approx 1$):
	\begin{equation}
		\omega_{ni} \triangleq \bar{K}_{ni}\,\psi_{ni} \ge 0,
		\label{eq:composite_weight}
	\end{equation}
	\begin{eqnarray}
		\mathbf{R}_n &=& \lambda \mathbf{R}_{n-1} + \sum_{i=n-L}^{n-1} \omega_{ni}\,\mathbf{x}_{ni}\mathbf{x}_{ni}^H, \nonumber \\
		\mathbf{R}_0 &=& \delta\,\mathbf{I}_M.
		\label{eq:Rn_rec}
	\end{eqnarray}
	Initializing $\mathbf{P}_{n}^{(n-L)} = \lambda^{-1}\mathbf{P}_{n-1}$ ($\mathbf{P}_n = \mathbf{R}_n^{-1}$), the Sherman--Morrison--Woodbury recursion over $i = n-L,\ldots,n-1$ is
	\begin{eqnarray}
		\mathbf{k}_{n,i} &=& \frac{\mathbf{P}_{n}^{(i)}\,\mathbf{x}_{ni}}{1 + \omega_{ni}\,\mathbf{x}_{ni}^H \mathbf{P}_{n}^{(i)} \mathbf{x}_{ni}}, \nonumber \\
		\mathbf{P}_{n}^{(i+1)} &=& \mathbf{P}_{n}^{(i)} - \omega_{ni}\,\mathbf{k}_{n,i}\,\mathbf{x}_{ni}^H \mathbf{P}_{n}^{(i)},
		\label{eq:woodbury_step}
	\end{eqnarray}
	with $\mathbf{P}_n = \mathbf{P}_n^{(n)}$, followed by
	\begin{equation}
		\mathbf{w}_{n+1} = \mathbf{w}_n + \mu\,\mathbf{P}_n \sum_{i=n-L}^{n-1} \omega_{ni}\,(e_n - e_i)\,\mathbf{x}_{ni}.
		\label{eq:newton_gse_wls}
	\end{equation}
	If an outlier drives $\omega_{ni} \to 0$, $\mathbf{k}_{n,i} \to \mathbf{0}$ and $\mathbf{P}_n^{(i+1)} \approx \mathbf{P}_n^{(i)}$; if $\omega_{ni}$ vanishes across an entire window during prolonged bursts while $\lambda < 1$, $\mathbf{P}_n \approx \lambda^{-1}\mathbf{P}_{n-1}$ can grow, so $\lambda$ near $1$ and conservative $\mu$ are recommended under severe bursts. Algorithm~\ref{alg:newtonGSE} requires $\mathcal{O}(LM^2)$ operations per iteration for $n > L$ (and holds weights/inverse constant for $n \le L$).
	
	\begin{algorithm}[t]
		\caption{Newton-Based Generalized Shannon Entropy (Newton-GSE) Algorithm}\label{alg:newtonGSE}
		\begin{algorithmic}[1]
			\Require $\mathbf{w}_0 = \mathbf{0}$, $\alpha > 0$, $\beta > 0$, $L$, $\mu$, $\lambda \in (0,1]$, $\delta > 0$, $\varepsilon > 0$, $\mathbf{P}_0 = \delta^{-1}\mathbf{I}_M$.
			\For{$n = 1, 2, \ldots$}
			\State Compute $y_n = \mathbf{w}_n^H \mathbf{x}_n$ and $e_n = d_n - y_n$.
			\If{$n > L$}
			\State $\mathbf{g}_n = \mathbf{0}$
			\For{$i = n-L, \ldots, n-1$}
			\State $\Delta e_{ni} = e_n - e_i$, \quad $\mathbf{x}_{ni} = \mathbf{x}_n - \mathbf{x}_i$.
			\State $K_{ni} = \exp\!\left(-|\Delta e_{ni}|^\alpha / \beta^\alpha\right)$, \quad $\psi_{ni} = \left(|\Delta e_{ni}|^2 + \varepsilon_{ni}\right)^{(\alpha-2)/2}$.
			\EndFor
			\State $S_n = \sum_{j=n-L}^{n-1} K_{nj}$.
			\For{$i = n-L, \ldots, n-1$}
			\State $\bar{K}_{ni} = K_{ni}/S_n$, \quad $\omega_{ni} = \bar{K}_{ni}\psi_{ni}$.
			\State $\mathbf{g}_n \leftarrow \mathbf{g}_n + \omega_{ni}\,\Delta e_{ni}\,\mathbf{x}_{ni}$
			\EndFor
			\State Set $\mathbf{P}_n^{(n-L)} = \lambda^{-1}\mathbf{P}_{n-1}$.
			\For{$i = n-L, \ldots, n-1$}
			\State $\mathbf{k}_{n,i} = \dfrac{\mathbf{P}_n^{(i)}\mathbf{x}_{ni}}{1 + \omega_{ni}\,\mathbf{x}_{ni}^H \mathbf{P}_n^{(i)} \mathbf{x}_{ni}}$
			\State $\mathbf{P}_n^{(i+1)} = \mathbf{P}_n^{(i)} - \omega_{ni}\,\mathbf{k}_{n,i}\,\mathbf{x}_{ni}^H \mathbf{P}_n^{(i)}$
			\EndFor
			\State $\mathbf{P}_n = \mathbf{P}_n^{(n)}$, \quad $\mathbf{w}_{n+1} = \mathbf{w}_n + \mu\,\mathbf{P}_n\,\mathbf{g}_n$
			\Else
			\State $\mathbf{w}_{n+1} = \mathbf{w}_n$, \quad $\mathbf{P}_n = \mathbf{P}_{n-1}$
			\EndIf
			\EndFor
		\end{algorithmic}
	\end{algorithm}
	
	\section{STABILITY, CONVERGENCE, AND STEADY-STATE MSD ANALYSIS}\label{sec4}
	
	Extending \cite{ref20} to $\omega_{ni} = \bar{K}_{ni}\psi_{ni}$ and $\mathbf{P}_n$, we invoke standard statistical assumptions \cite{ref1,ref8,ref20}:
	
	\begin{assumption}\label{assump:stat}
		(A1) $\{\mathbf{x}_n\}$ is zero-mean, stationary, circularly symmetric with $\mathbf{R}_{xx} = \mathbb{E}\{\mathbf{x}_n \mathbf{x}_n^H\} \succ \mathbf{0}$.
		(A2) $\{v_n\}$ is zero-mean, i.i.d., circularly symmetric, and independent of $\{\mathbf{x}_m\}$ for all $n,m$.
		(A3) Under small effective updates and quasi-stationarity, $\tilde{\mathbf{w}}_n$ is approximately independent of $\mathbf{x}_{ni}$ and $\omega_{ni}$, and $\mathbf{P}_n$ varies slowly around $\bar{\mathbf{P}}_n = \mathbb{E}\{\mathbf{P}_n\}$ (an approximation best suited near convergence or small steps since $\omega_{ni}$ depends on $\Delta e_{ni}$).
	\end{assumption}
	
	\subsection{Weight-Error Evolution Model}
	Using \eqref{eq:sys_model} and \eqref{eq:error_def}, $\Delta e_{ni} = \tilde{\mathbf{w}}_n^H \mathbf{x}_{ni} + (\tilde{\mathbf{w}}_i - \tilde{\mathbf{w}}_n)^H \mathbf{x}_i + v_{ni} \approx \tilde{\mathbf{w}}_n^H \mathbf{x}_{ni} + v_{ni}$ ($v_{ni} \triangleq v_n - v_i$), neglecting small weight drift \cite{ref20}. Subtracting \eqref{eq:newton_gse_wls} from $\mathbf{w}_o$ gives
	\begin{equation}
		\tilde{\mathbf{w}}_{n+1}
		= \left(\mathbf{I}_M - \mu\,\mathbf{P}_n \hat{\mathbf{R}}_{xx,n}^{W}\right)\tilde{\mathbf{w}}_n
		- \mu\,\mathbf{P}_n \sum_{i=n-L}^{n-1} \omega_{ni}\,\mathbf{x}_{ni}\,v_{ni}^*,
		\label{eq:werr_evol}
	\end{equation}
	where $\hat{\mathbf{R}}_{xx,n}^{W} \triangleq \sum_{i=n-L}^{n-1} \omega_{ni}\,\mathbf{x}_{ni}\mathbf{x}_{ni}^H$ and
	\begin{equation}
		\mathbf{R}_{xx}^{W} \triangleq \mathbb{E}\!\left\{\hat{\mathbf{R}}_{xx,n}^{W}\right\}
		\approx L\,\bar{\omega}\,\mathbf{R}_{\Delta x},
		\label{eq:RxxW}
	\end{equation}
	with $\bar{\omega} \triangleq \mathbb{E}\{\omega_{ni}\} > 0$ and $\mathbf{R}_{\Delta x} \triangleq \mathbb{E}\{\mathbf{x}_{ni}\mathbf{x}_{ni}^H\} = 2\mathbf{R}_{xx} - \mathbf{R}_{xx}(n-i) - \mathbf{R}_{xx}^H(n-i) \succ \mathbf{0}$ ($\mathbf{R}_{xx}(n-i) \triangleq \mathbb{E}\{\mathbf{x}_n\mathbf{x}_i^H\}$).
	
	\subsection{Mean Stability Analysis}
	
	\begin{theorem}[Mean Stability Condition]\label{thm:mean_stab}
		Under Assumption~\ref{assump:stat}, $\mathbb{E}\{\tilde{\mathbf{w}}_n\} \to \mathbf{0}$ as $n\to\infty$ iff
		\begin{equation}
			0 < \mu < \frac{2}{\lambda_{\max}\!\left(\bar{\mathbf{P}}_n \mathbf{R}_{xx}^{W}\right)}.
			\label{eq:mean_bound}
		\end{equation}
		In the quasi-stationary limit $\mathbf{R}_n \approx \frac{1}{1-\lambda}\mathbf{R}_{xx}^{W}$ and $\bar{\mathbf{P}}_n \approx (1-\lambda)(\mathbf{R}_{xx}^{W})^{-1}$ (neglecting $\mathbb{E}\{\mathbf{R}_n^{-1}\}$ vs.\ $[\mathbb{E}\{\mathbf{R}_n\}]^{-1}$ differences), this gives the loose bound
		\begin{equation}
			0 < \mu < \frac{2}{1 - \lambda}.
			\label{eq:mean_bound_ss}
		\end{equation}
	\end{theorem}
	
	\begin{proof}
		Taking expectations in \eqref{eq:werr_evol} under Assumption~\ref{assump:stat} gives $\mathbb{E}\{\omega_{ni}\mathbf{x}_{ni}v_{ni}^*\} = \mathbf{0}$ and $\mathbb{E}\{\tilde{\mathbf{w}}_{n+1}\} = (\mathbf{I}_M - \mu\,\bar{\mathbf{P}}_n \mathbf{R}_{xx}^{W})\mathbb{E}\{\tilde{\mathbf{w}}_n\}$. Since $\bar{\mathbf{P}}_n \mathbf{R}_{xx}^{W}$ is similar to $(\mathbf{R}_{xx}^{W})^{1/2}\bar{\mathbf{P}}_n(\mathbf{R}_{xx}^{W})^{1/2} \succ \mathbf{0}$, its eigenvalues $\nu_m > 0$ are real, so $|1 - \mu\nu_m| < 1$ for all $m$ yields \eqref{eq:mean_bound}, and $\bar{\mathbf{P}}_\infty\mathbf{R}_{xx}^W \approx (1-\lambda)\mathbf{I}_M$ yields \eqref{eq:mean_bound_ss}.
	\end{proof}
	
	Premultiplying by $\bar{\mathbf{P}}_n$ reduces the impact of the eigenvalue spread $\chi(\mathbf{R}_{\Delta x})$ across modes compared with unpreconditioned gradient descent.
	
	\subsection{Mean-Square Stability and Steady-State MSD Analysis}
	For Hermitian positive-definite $\boldsymbol{\Sigma} \in \mathbb{C}^{M \times M}$ and $\|\tilde{\mathbf{w}}_n\|_{\boldsymbol{\Sigma}}^2 \triangleq \tilde{\mathbf{w}}_n^H \boldsymbol{\Sigma} \tilde{\mathbf{w}}_n$, taking expectations of $\|\tilde{\mathbf{w}}_{n+1}\|_{\boldsymbol{\Sigma}}^2$ from \eqref{eq:werr_evol} under Assumption~\ref{assump:stat} gives \cite{ref1}
	\begin{equation}
		\mathbb{E}\!\left\{\|\tilde{\mathbf{w}}_{n+1}\|_{\boldsymbol{\Sigma}}^2\right\}
		= \mathbb{E}\!\left\{\|\tilde{\mathbf{w}}_n\|_{\boldsymbol{\Sigma}'_n}^2\right\}
		+ \mu^2\,\mathrm{Tr}\!\left(\boldsymbol{\Sigma}\,\bar{\mathbf{P}}_n \mathbf{Q}_n \bar{\mathbf{P}}_n^H\right),
		\label{eq:variance_rel}
	\end{equation}
	where $\boldsymbol{\Sigma}'_n \triangleq \mathbb{E}\!\left\{(\mathbf{I}_M - \mu\,\mathbf{P}_n \hat{\mathbf{R}}_{xx,n}^{W})^H \boldsymbol{\Sigma}(\mathbf{I}_M - \mu\,\mathbf{P}_n \hat{\mathbf{R}}_{xx,n}^{W})\right\}$ and
	\begin{equation}
		\mathbf{Q}_n \triangleq \mathbb{E}\!\left\{\left(\sum_{i=n-L}^{n-1} \omega_{ni}\,\mathbf{x}_{ni}\,v_{ni}^*\right)\left(\sum_{j=n-L}^{n-1} \omega_{nj}\,\mathbf{x}_{nj}\,v_{nj}^*\right)^H\right\}.
		\label{eq:Qn_def}
	\end{equation}
	With $\boldsymbol{\sigma} \triangleq \mathrm{vec}(\boldsymbol{\Sigma}) \in \mathbb{C}^{M^2}$,
	\begin{equation}
		\mathbb{E}\!\left\{\|\tilde{\mathbf{w}}_{n+1}\|_{\boldsymbol{\sigma}}^2\right\}
		= \mathbb{E}\!\left\{\|\tilde{\mathbf{w}}_n\|_{\mathbf{F}_n \boldsymbol{\sigma}}^2\right\}
		+ \mu^2\,\mathrm{vec}\!\left(\bar{\mathbf{P}}_n \mathbf{Q}_n \bar{\mathbf{P}}_n^H\right)^T \boldsymbol{\sigma},
		\label{eq:vec_var_rel}
	\end{equation}
	where $\mathbf{F}_n \triangleq \mathbb{E}\!\left\{(\mathbf{I}_M - \mu\,\mathbf{P}_n \hat{\mathbf{R}}_{xx,n}^{W})^T \otimes (\mathbf{I}_M - \mu\,\mathbf{P}_n \hat{\mathbf{R}}_{xx,n}^{W})^H\right\} \approx \mathbf{B}_n^T \otimes \mathbf{B}_n^H$ and $\mathbf{B}_n \triangleq \mathbf{I}_M - \mu\,\bar{\mathbf{P}}_n \mathbf{R}_{xx}^{W}$.
	
	\begin{theorem}[Mean-Square Stability and Steady-State MSD Approximation]\label{thm:ms_stab_msd}
		Under Assumption~\ref{assump:stat}, Newton-GSE is mean-square stable if $\mathbf{F}_\infty = \lim_{n\to\infty}\mathbf{F}_n$ is Schur stable ($\rho(\mathbf{F}_\infty) < 1$), holding when
		\begin{equation}
			0 < \mu < \min\!\left\{\frac{2}{\lambda_{\max}\!\left(\bar{\mathbf{P}}_\infty \mathbf{R}_{xx}^{W}\right)},\; \mu_{\mathrm{ms}}\right\},
			\label{eq:ms_bound}
		\end{equation}
		where $\mu_{\mathrm{ms}} \sim \mathcal{O}\!\left(\frac{\lambda_{\min}(\bar{\mathbf{P}}_\infty \mathbf{R}_{xx}^{W})}{\mathbb{E}\{\|\mathbf{P}_\infty\hat{\mathbf{R}}_{xx,n}^{W}\|_F^2\}}\right)$ accounts for second- and fourth-order fluctuations of $\mathbf{P}_n\hat{\mathbf{R}}_{xx,n}^{W}$. Under $\mathbf{F}_\infty \approx \mathbf{B}_\infty^T \otimes \mathbf{B}_\infty^H$ and $\bar{\mathbf{P}}_\infty \approx (1-\lambda)(\mathbf{R}_{xx}^{W})^{-1}$, the steady-state MSD $\mathrm{MSD}_\infty \triangleq \lim_{n\to\infty} \mathbb{E}\{\|\tilde{\mathbf{w}}_n\|^2\}$ is approximated by
		\begin{equation}
			\mathrm{MSD}_\infty
			\approx \mu^2\,\mathrm{vec}(\mathbf{I}_M)^T (\mathbf{I}_{M^2} - \mathbf{F}_\infty)^{-1}
			\mathrm{vec}\!\left(\bar{\mathbf{P}}_\infty \mathbf{Q}_\infty \bar{\mathbf{P}}_\infty^H\right),
			\label{eq:msd_closed}
		\end{equation}
		with $\mathbf{Q}_\infty = \lim_{n\to\infty}\mathbf{Q}_n$.
	\end{theorem}
	
	\begin{proof}
		Unrolling \eqref{eq:vec_var_rel} shows finiteness for any positive-definite $\boldsymbol{\Sigma}$ when $\rho(\mathbf{F}_\infty) < 1$. Since $\mathbf{B}_\infty$ has real eigenvalues $1 - \mu\nu_m$, $\mathbf{B}_\infty^T \otimes \mathbf{B}_\infty^H$ has eigenvalues $(1-\mu\nu_m)(1-\mu\nu_\ell)$ inside the unit circle under \eqref{eq:mean_bound}, while $\mathcal{O}(\mu^2)$ fluctuations of $\mathbf{P}_n\hat{\mathbf{R}}_{xx,n}^W$ impose $\mu < \mu_{\mathrm{ms}}$ \cite{ref1}. Setting $(\mathbf{I}_{M^2} - \mathbf{F}_\infty)\boldsymbol{\sigma} = \mathrm{vec}(\mathbf{I}_M)$ as $n\to\infty$ in \eqref{eq:vec_var_rel} gives \eqref{eq:msd_closed}.
	\end{proof}
	
	\begin{corollary}[Explicit Evaluation for White Inputs and Weakly Correlated Pairwise Differences]\label{cor:white_msd}
		For white inputs $\mathbf{R}_{xx} = \sigma_x^2 \mathbf{I}_M$ ($\mathbf{R}_{\Delta x} = 2\sigma_x^2 \mathbf{I}_M$, $\mathbf{R}_{xx}^W \approx 2L\bar{\omega}_\infty\sigma_x^2\mathbf{I}_M$, $\bar{\mathbf{P}}_\infty \approx \frac{1-\lambda}{2L\bar{\omega}_\infty\sigma_x^2}\mathbf{I}_M$), approximating $\mathbf{Q}_\infty \approx L\,\xi_{\alpha,\beta}\,\mathbf{R}_{\Delta x} = 2L\,\xi_{\alpha,\beta}\,\sigma_x^2\mathbf{I}_M$ (noting $v_{ni} = v_n - v_i$ share $v_n$ and are weakly correlated) with $\xi_{\alpha,\beta} \triangleq \mathbb{E}\{\omega_{ni}^2 |v_{ni}|^2\}$ and $\mathbf{B}_\infty \approx [1-\mu(1-\lambda)]\mathbf{I}_M$ in \eqref{eq:msd_closed} yields
		\begin{equation}
			\mathrm{MSD}_\infty
			\approx \frac{\mu (1-\lambda) M}{2 - \mu(1-\lambda)} \cdot \frac{\xi_{\alpha,\beta}}{2 L\,\bar{\omega}_\infty^2\,\sigma_x^2}.
			\label{eq:msd_explicit}
		\end{equation}
	\end{corollary}
	
	Large $|v_{ni}|$ during outliers attenuates $\bar{K}_{ni} \propto \exp(-|v_{ni}|^\alpha/\beta^\alpha)$ (and $\psi_{ni}$ for $\alpha<2$), keeping $\xi_{\alpha,\beta}$ bounded even as $\mathbb{E}\{|v_{ni}|^2\}\to\infty$, while larger $L$ or $\lambda \to 1$ scales steady-state error by $1/L$ and $(1-\lambda)$.
	
\section{SIMULATION FRAMEWORK AND PERFORMANCE EVALUATION}\label{sec5}

In this section, we evaluate the empirical performance of the proposed Newton-GSE adaptive filtering algorithm via extensive Monte Carlo simulations and verify the accuracy of the theoretical steady-state $\mathrm{MSD}$ expressions derived in \eqref{eq:msd_closed}--\eqref{eq:msd_explicit}. To establish a comprehensive benchmark, Newton-GSE is compared against established information-theoretic algorithms sharing the same generalized Gaussian shape parameter ($\alpha = 1.5$), namely GMCC \cite{ref6}, GMEE \cite{ref71}, and first-order Gradient-GSE (which reduces to the Gaussian gradient-SE method of \cite{ref20} when $\alpha = 2$), as well as the Gaussian-kernel Newton-SE ($\alpha = 2$) reference in the computational complexity analysis.

 \section{SIMULATION FRAMEWORK AND PERFORMANCE EVALUATION}\label{sec5}
 
 In this section, we evaluate the empirical performance of the proposed Newton-GSE adaptive filtering algorithm via extensive Monte Carlo simulations and verify the accuracy of the theoretical steady-state $\mathrm{MSD}$ expressions derived in \eqref{eq:msd_closed}--\eqref{eq:msd_explicit}. To establish a comprehensive benchmark, Newton-GSE is compared against established information-theoretic algorithms sharing the same generalized Gaussian shape parameter ($\alpha = 1.5$), namely GMCC \cite{ref42}, GMEE \cite{ref71}, and first-order Gradient-GSE (which reduces to the Gaussian gradient-SE method of \cite{ref20} when $\alpha = 2$), as well as the Gaussian-kernel Newton-SE ($\alpha = 2$) reference in the computational complexity analysis.
 
 \subsection{Simulation Setup and Impulsive Noise Model}
 We consider a complex-valued unknown system identification scenario in which the target finite-impulse-response (FIR) channel $\mathbf{w}_o \in \mathbb{C}^M$ has length $M = 10$ and is normalized to unit Euclidean norm ($\|\mathbf{w}_o\|_2 = 1$). Unless stated otherwise, all learning curves and steady-state metrics are obtained over $1000$ iterations and ensemble-averaged across $50$ independent Monte Carlo trials. To test convergence under correlated excitations with a large eigenvalue spread, the input regressor sequence $\{x_n\}$ is generated from a first-order complex autoregressive ($\mathrm{AR}(1)$) process with pole $\rho = 0.9$ and normalized to unit variance. The additive measurement noise $v_n$ follows a two-component contaminated Gaussian (Bernoulli--Gaussian) impulsive noise model \cite{ref6,ref20}:
 \begin{equation}
 	v_n = (1 - b_n)\,v_{1,n} + b_n\,v_{2,n},
 	\label{eq:bg_noise}
 \end{equation}
 where $b_n \in \{0,1\}$ is an i.i.d.\ Bernoulli random variable governing outlier occurrence with probability $\Pr(b_n = 1) = 0.2$ ($\Pr(b_n = 0) = 0.8$), $v_{1,n} \sim \mathcal{CN}(0, \sigma_1^2)$ with $\sigma_1^2 = 10^{-3}$ represents nominal background thermal noise, and $v_{2,n} \sim \mathcal{CN}(0, \sigma_2^2)$ with $\sigma_2^2 = 100$ models severe high-energy impulsive bursts.
 
 Unless otherwise specified, the proposed Newton-GSE filter is configured with shape parameter $\alpha = 1.5$, kernel scale $\beta = 2.0$, sliding KDE window length $L = 10$, forgetting factor $\lambda = 0.99$, singularity regularization $\varepsilon = 10^{-6}$, initial inverse correlation matrix $\mathbf{P}_0 = 10^3\mathbf{I}_M$ ($\delta = 10^{-3}$), and step size $\mu = 0.8$. The parameter settings for all competing algorithms are summarized in Table~\ref{tab:msd_summary}. Estimation accuracy is quantified via the normalized mean-square deviation in decibels, $\mathrm{MSD}_n = 10\log_{10}\mathbb{E}\{\|\tilde{\mathbf{w}}_n\|_2^2\}$, where steady-state values are computed by averaging over the final $200$ iterations after convergence.
 
 \begin{table}[t]
 	\centering
 	\caption{Summary of adaptive algorithm parameters.}\label{tab:msd_summary}
 	\resizebox{\columnwidth}{!}{%
 		\begin{tabular}{lc}
 			\toprule
 			\textbf{Algorithm} & \textbf{Parameters} \\
 			\midrule
 			GMCC \cite{ref42} & $\mu = 0.05,\ \alpha = 1.5,\ \beta = 2.0$ \\
 			GMEE \cite{ref71} & $\mu = 0.05,\ \alpha = 1.5,\ \beta = 2.0,\ L = 10$ \\
 			Gradient-GSE \cite{ref20} & $\mu = 0.05,\ \alpha = 1.5,\ \beta = 2.0,\ L = 10$ \\
 			Newton-GSE (Proposed) & $\mu = 0.8,\ \alpha = 1.5,\ \beta = 2.0,\ L = 10,\ \lambda = 0.99$ \\
 			\bottomrule
 		\end{tabular}%
 	}
 \end{table}
 
 \subsection{Computational Complexity Comparison}
 Table~\ref{tab:complexity} compares the per-iteration computational complexity of the evaluated algorithms in terms of multiplications, additions, and nonlinear/fractional-power evaluations (counting each complex product as one multiplication; real-valued multiplication counts scale by approximately $4\times$). By leveraging the sequential Sherman--Morrison--Woodbury recursion in \eqref{eq:woodbury_step}, Newton-GSE completely avoids direct $\mathcal{O}(M^3)$ matrix inversions and achieves an overall complexity of $\mathcal{O}(LM^2)$ operations per iteration. Compared with the Gaussian-kernel Newton-SE ($\alpha = 2$), the generalized shape parameter $\alpha \neq 2$ introduces an overhead of only $LM + L$ multiplications, $L$ additions, and $2L$ fractional-power operations $(\cdot)^\alpha$ (in addition to the $L$ exponential evaluations common to window-based KDE methods), while providing substantially enhanced tail-shaping flexibility.
 
 \begin{table}[t]
 	\centering
 	\caption{Per-iteration complexity ($M$: filter length, $L$: window length).}\label{tab:complexity}
 	\resizebox{\columnwidth}{!}{%
 		\begin{tabular}{lccc}
 			\toprule
 			\textbf{Algorithm} & \textbf{Multiplications} & \textbf{Additions} & \textbf{Nonlinear / Power Ops.} \\
 			\midrule
 			LMS \cite{ref1} & $2M + 1$ & $2M$ & $0$ \\
 			RLS \cite{ref1} & $4M^2 + 4M$ & $3M^2 + 2M$ & $0$ \\
 			MCC \cite{ref5} & $2M + 3$ & $2M + 1$ & $1\ \exp(\cdot)$ \\
 			GMCC \cite{ref42} & $2M + 4$ & $2M + 1$ & $1\ \exp(\cdot),\ 2\ (\cdot)^{\alpha}$ \\
 			MEE / GMEE \cite{ref7, ref71} & $2LM + 2L + M$ & $3LM + L$ & $L\ \exp(\cdot),\ 2L\ (\cdot)^{\alpha}$ \\
 			Gradient-SE \cite{ref20} & $2LM + 3L + M$ & $3LM + 2L$ & $L\ \exp(\cdot)$ \\
 			Newton-SE ($\alpha=2$) & $4LM^2 + 5LM + M^2$ & $3LM^2 + 4LM$ & $L\ \exp(\cdot)$ \\
 			Newton-GSE (Proposed) & $4LM^2 + 6LM + M^2$ & $3LM^2 + 5LM$ & $L\ \exp(\cdot),\ 2L\ (\cdot)^{\alpha}$ \\
 			\bottomrule
 		\end{tabular}%
 	}
 \end{table}
 
 \subsection{Numerical Experiments and Performance Discussion}
 
 \subsubsection{Convergence Rate and Theory--Simulation Comparison}
\begin{figure}[t]
 	\centering
 	\includegraphics[width=\columnwidth]{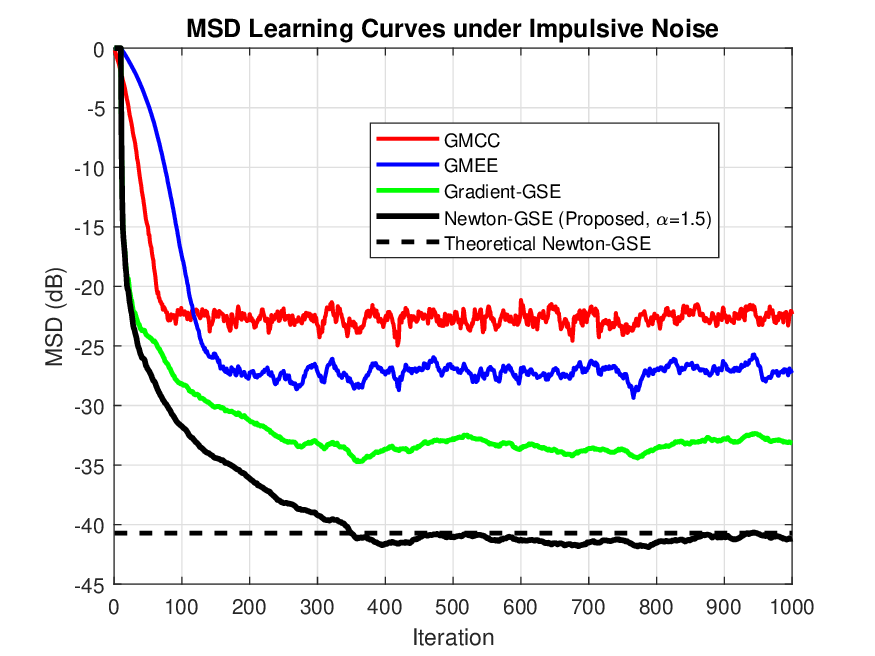}
 	\caption{Ensemble-averaged $\mathrm{MSD}$ learning curves (in dB, $50$ trials) versus iteration index under Bernoulli--Gaussian impulsive noise ($\Pr(b_n=1)=0.2$) and theoretical steady-state prediction from \eqref{eq:msd_closed}--\eqref{eq:msd_explicit}.}
 	\label{fig:fig1}
 \end{figure}

 Fig.~\ref{fig:fig1} illustrates the ensemble-averaged $\mathrm{MSD}_n$ learning curves (in dB) over $1000$ iterations under the Bernoulli--Gaussian impulsive noise environment in \eqref{eq:bg_noise}. Several key observations can be drawn from Fig.~\ref{fig:fig1}:
 \begin{itemize}
 	\item \textbf{Superior Steady-State Precision:} After initial transient adaptation, GMCC levels off around $-22.5$~dB and GMEE stabilizes near $-27$~dB, whereas first-order Gradient-GSE benefits from the logarithmic Shannon entropy normalization and reaches roughly $-33$~dB. By combining the GGK-based Shannon entropy cost with second-order curvature preconditioning, Newton-GSE achieves the lowest steady-state $\mathrm{MSD}$ of approximately $-41$~dB, outperforming GMCC, GMEE, and Gradient-GSE by roughly $18.5$~dB, $14$~dB, and $8$~dB, respectively.
 	\item \textbf{Accelerated Tracking on Correlated Inputs:} Due to the strongly correlated $\mathrm{AR}(1)$ input ($\rho = 0.9$), first-order algorithms require small step sizes ($\mu = 0.05$) to maintain stability under frequent $20\%$ impulsive bursts, slowing their asymptotic descent. In contrast, premultiplying the gradient by $\mathbf{P}_n$ whitens the modal eigenvalue spread of $\mathbf{R}_{\Delta x}$ and enables a large step size ($\mu = 0.8$), allowing Newton-GSE to cross $-30$~dB within roughly $90$ iterations and settle near $-41$~dB around iteration $360$ with smooth variance trajectories.
 	\item \textbf{Validation of Theoretical MSD Analysis:} The dashed horizontal line in Fig.~\ref{fig:fig1} depicts the theoretical steady-state $\mathrm{MSD}$ predicted by \eqref{eq:msd_closed}--\eqref{eq:msd_explicit}, which evaluates to $-40.7$~dB. The close agreement (within $0.3$~dB) between the simulated curve and the analytical prediction confirms the validity of our statistical analysis, with the minor residual offset attributable to the finite step size ($\mu = 0.8$), weak correlation among overlapping sliding-window differences, and the small-step separation approximation in Assumption~\ref{assump:stat}.
 \end{itemize}
 
 \subsubsection{Impact of SNR on Steady-State MSD}
\begin{figure}[t]
 	\centering
 	\includegraphics[width=\columnwidth]{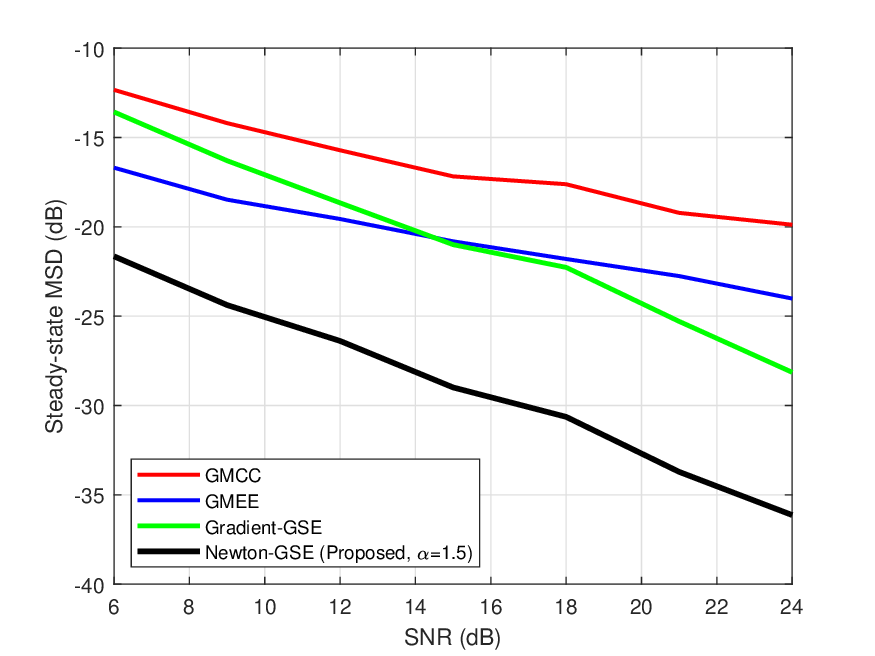}
 	\caption{Steady-state $\mathrm{MSD}$ (in dB, averaged over $50$ trials) versus background $\mathrm{SNR}$ from $6$~dB to $24$~dB under impulsive noise.}
 	\label{fig:fig2}
 \end{figure}

 Fig.~\ref{fig:fig2} examines the steady-state $\mathrm{MSD}$ (in dB) as a function of the background signal-to-noise ratio ($\mathrm{SNR}$) varied from $6$~dB to $24$~dB while maintaining the $20\%$ Bernoulli--Gaussian impulsive component. Across the entire $\mathrm{SNR}$ sweep, Newton-GSE consistently achieves the lowest estimation error, improving monotonically from approximately $-21.6$~dB at $\mathrm{SNR} = 6$~dB to $-36.1$~dB at $\mathrm{SNR} = 24$~dB. At $\mathrm{SNR} = 24$~dB, Newton-GSE provides a steady-state gain of roughly $8$~dB over Gradient-GSE ($-28.1$~dB), $12.1$~dB over GMEE ($-24.0$~dB), and $16.2$~dB over GMCC ($-19.9$~dB). Notably, while GMEE achieves slightly lower $\mathrm{MSD}$ than Gradient-GSE in the low-$\mathrm{SNR}$ regime ($\mathrm{SNR} < 15$~dB), Gradient-GSE surpasses GMEE for $\mathrm{SNR} \ge 15$~dB as the logarithmic normalization sharpens error concentration; meanwhile, Newton-GSE preserves a substantial margin across both low- and high-$\mathrm{SNR}$ regimes by keeping the effective robust noise power $\xi_{\alpha,\beta} = \mathbb{E}\{\omega_{ni}^2|v_{ni}|^2\}$ bounded while scaling updates via $\mathbf{P}_n$.
 
 \subsubsection{Sensitivity to Kernel Size ($\beta$)}
\begin{figure}[t]
 	\centering
 	\includegraphics[width=\columnwidth]{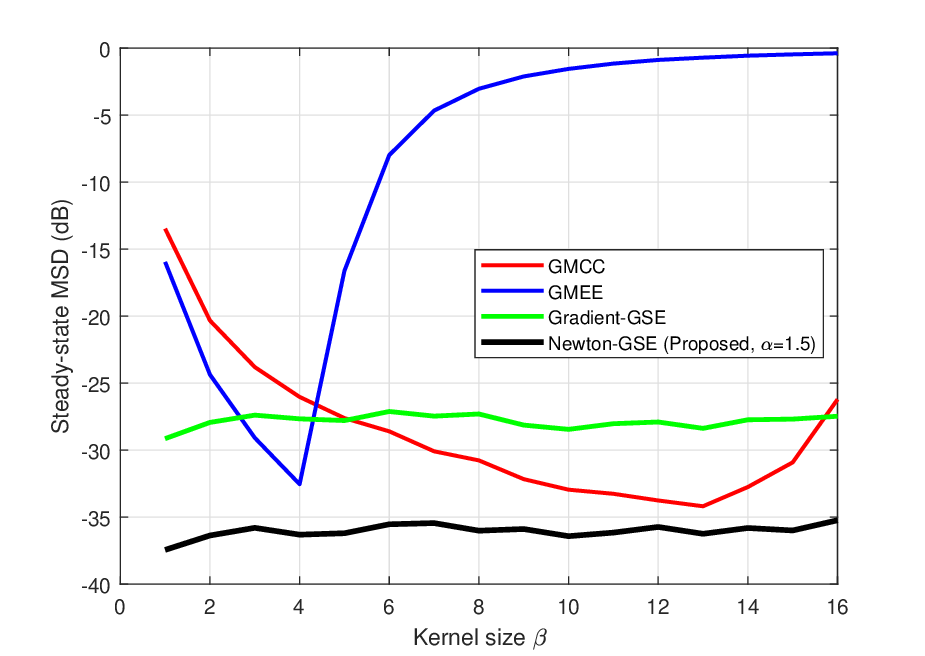}
 	\caption{Steady-state $\mathrm{MSD}$ (in dB, averaged over $50$ trials) versus kernel scale parameter $\beta \in [1, 16]$.}
 	\label{fig:fig3}
 \end{figure}

 Fig.~\ref{fig:fig3} evaluates the sensitivity of steady-state $\mathrm{MSD}$ (in dB) to the kernel scale parameter $\beta$ swept across $\beta \in [1, 16]$. Because selecting an optimal kernel width is often difficult in non-stationary noise environments, insensitivity to $\beta$ is a critical practical advantage:
 \begin{itemize}
 	\item GMEE exhibits high sensitivity to $\beta$: it reaches a sharp minimum of approximately $-32.5$~dB at $\beta = 4$, but degrades rapidly to $-16$~dB at $\beta = 1$ and deteriorates severely above $\beta = 5$ (approaching $-0.4$~dB for $\beta \ge 12$) as wide kernels flatten the R\'enyi error-entropy gradient.
 	\item GMCC varies substantially across kernel widths, moving from $-13.5$~dB at $\beta = 1$ to a minimum near $-34.1$~dB at $\beta = 13$ before rising again toward $-26.2$~dB at $\beta = 16$.
 	\item By contrast, both Gradient-GSE (staying within $-27.1$~dB to $-29.0$~dB) and the proposed Newton-GSE remain remarkably flat across the entire range $\beta \in [1, 16]$. Specifically, Newton-GSE maintains a steady-state $\mathrm{MSD}$ tightly bounded between $-35.1$~dB and $-37.4$~dB without requiring fine-tuning of $\beta$. This robustness stems from the self-normalizing denominator $S_n = \sum_{j=n-L}^{n-1} K_{nj}$ in the Shannon entropy gradient \eqref{eq:gse_grad}, which automatically rescales pairwise kernel weights $\bar{K}_{ni}$ relative to the local error dispersion inside the sliding window.
 \end{itemize}
 
	\section{CONCLUSION}\label{sec6}
	We proposed a Newton-based Generalized Shannon Entropy (Newton-GSE) adaptive filter using GGK-based KDE. Using Wirtinger calculus, we derived the conjugate gradient and decomposed the GSE curvature into a positive semi-definite weighted correlation matrix, a power-exponent term, and a kernel-normalization cross term, showing how non-convex regions can produce indefinite curvature. Applying a frozen-kernel-and-power-weight approximation yields a positive semi-definite curvature matrix and an $\mathcal{O}(LM^2)$ recursive WLS update. Mean and mean-square stability conditions and a closed-form steady-state MSD expression were derived, highlighting how $\alpha$, normalized kernel weights, and second-order scaling suppress heavy-tailed disturbances and accelerate convergence.
	
	\section*{APPENDIX}
	\subsection{Derivation of the GGK Curvature Terms \eqref{eq:exact_hessian_ggk}}\label{app:hessian_ggk}
	Differentiating \eqref{eq:gse_grad} with respect to $\mathbf{w}_n^T$ via the product rule gives
	\begin{eqnarray}
		\frac{\partial \nabla J_{\alpha,\beta}(\mathbf{w}_n)}{\partial \mathbf{w}_n^T}
		&=& -\frac{\alpha}{2\beta^\alpha}\sum_{i=n-L}^{n-1} \bar{K}_{ni}\,\psi_{ni}\,\mathbf{x}_{ni}\frac{\partial \Delta e_{ni}}{\partial \mathbf{w}_n^T} \nonumber \\
		&& -\frac{\alpha}{2\beta^\alpha}\sum_{i=n-L}^{n-1} \bar{K}_{ni}\,\Delta e_{ni}\,\mathbf{x}_{ni}\frac{\partial \psi_{ni}}{\partial \mathbf{w}_n^T} \nonumber \\
		&& -\frac{\alpha}{2\beta^\alpha}\sum_{i=n-L}^{n-1} \psi_{ni}\,\Delta e_{ni}\,\mathbf{x}_{ni}\frac{\partial \bar{K}_{ni}}{\partial \mathbf{w}_n^T}. \nonumber \\
		\label{eq:app_prod}
	\end{eqnarray}
	Using $\partial \Delta e_{ni}/\partial \mathbf{w}_n^T = -\mathbf{x}_{ni}^T$ in the first term and pairing Hermitian outer products gives \eqref{eq:H_GN}. Substituting \eqref{eq:d_psi} into the second term (in Hermitian form) gives
	\begin{eqnarray}
		\mathbf{H}_{\mathrm{pow}}(\mathbf{w}_n)
		&=& -\frac{\alpha}{2\beta^\alpha}\sum_{i=n-L}^{n-1} \bar{K}_{ni}\,\Delta e_{ni}\,\mathbf{x}_{ni} \nonumber \\
		&& \quad \times \left(-\frac{\alpha-2}{2}\,\psi_{ni}\,\frac{\Delta e_{ni}^*}{|\Delta e_{ni}|_\varepsilon^2}\,\mathbf{x}_{ni}^H\right) \nonumber \\
		&=& \frac{\alpha(\alpha-2)}{4\beta^\alpha}
		\sum_{i=n-L}^{n-1} \bar{K}_{ni}\,\psi_{ni}\,\frac{|\Delta e_{ni}|^2}{|\Delta e_{ni}|_\varepsilon^2}\,\mathbf{x}_{ni}\mathbf{x}_{ni}^H, \nonumber \\
	\end{eqnarray}
	which is \eqref{eq:H_pow}. Substituting \eqref{eq:d_Kbar_ggk} into \eqref{eq:H_norm_raw} gives
	\begin{eqnarray}
		\mathbf{H}_{\mathrm{norm}}(\mathbf{w}_n)
		&=& -\frac{\alpha^2}{4\beta^{2\alpha}}\sum_{i=n-L}^{n-1} \bar{K}_{ni}\,\psi_{ni}\,\Delta e_{ni}\,\mathbf{x}_{ni} \nonumber \\
		&& \quad \times \left[\psi_{ni}\,\Delta e_{ni}^*\,\mathbf{x}_{ni}^H - \sum_{j=n-L}^{n-1} \bar{K}_{nj}\,\psi_{nj}\,\Delta e_{nj}^*\,\mathbf{x}_{nj}^H\right] \nonumber \\
		&=& -\frac{\alpha^2}{4\beta^{2\alpha}}\sum_{i=n-L}^{n-1} \bar{K}_{ni}\,\psi_{ni}^2\,|\Delta e_{ni}|^2\,\mathbf{x}_{ni}\mathbf{x}_{ni}^H \nonumber \\
		&& \quad + \frac{\alpha^2}{4\beta^{2\alpha}}\,\mathbf{g}_n\mathbf{g}_n^H,
		\label{eq:app_hnorm}
	\end{eqnarray}
	yielding \eqref{eq:H_norm}. Summing \eqref{eq:H_GN}, \eqref{eq:H_pow}, and \eqref{eq:H_norm} and factoring $\frac{\alpha}{2\beta^\alpha}\bar{K}_{ni}\psi_{ni}\mathbf{x}_{ni}\mathbf{x}_{ni}^H$ yields \eqref{eq:exact_hessian_ggk}.

	\begin{IEEEbiography}{Mojtaba Hajiabadi}{\space}photograph and biography not available at the time of publication.
	\end{IEEEbiography}
	
	\begin{IEEEbiography}{Mohammad Salman}{\space}photograph and biography not available at the time of publication.
	\end{IEEEbiography}
	
	\begin{IEEEbiography}{Hasan Abuhilal}{\space}photograph and biography not available at the time of publication.
	\end{IEEEbiography}
	
	\begin{IEEEbiography}{Hadi Zayyani}{\space}photograph and biography not available at the time of publication.
	\end{IEEEbiography}
	
\end{document}